\documentclass[reprint,showpacs,preprintnumbers,amsmath,amssymb,nofootinbib,prl,aps]{revtex4-2}

\usepackage{graphicx}
\usepackage{color}
\usepackage{comment}
\usepackage[normalem]{ulem}
\usepackage{bm}
\usepackage{xcolor}

\begin{document}

\title{Anomalous Low-Energy Thermal Transport in the 1/9 Magnetization Plateau of a Kagome Antiferromagnet}
\author{Suguru~Hosoi$^1$}\email{shosoi@lanl.gov}
\author{Andrew~AbdelMalak$^2$}
\author{Jui-Lin~Chin$^2$}
\author{Minseong~Lee$^3$}
\author{Eun~Sang~Choi$^4$}
\author{Filip~Ronning$^1$}
\author{Shota~Suetsugu$^5$}
\author{Zhengyang~Liao$^6$}
\author{Yuqian~Zhao$^6$}
\author{Boqiang~Li$^6$}
\author{Yuesheng~Li$^6$}
\author{Tomoya~Asaba$^2$}
\author{Yuji~Matsuda$^1$}\email{matsuda@lanl.gov}

\affiliation{$^1$Materials Physics and Applications $-$ Quantum, Los Alamos National Laboratory, Los Alamos, New Mexico 87545, USA}
\affiliation{$^2$Department of Physics, University of Virginia, Charlottesville, Virginia 22904, USA}
\affiliation{$^3$National High Magnetic Field Laboratory, Los Alamos National Laboratory, Los Alamos, New Mexico  87545, USA}
\affiliation{$^4$National High Magnetic Field Laboratory, Florida State University, Tallahassee, Florida 32310-3706, USA}
\affiliation{$^5$Department of Applied Physics, The University of Tokyo, Tokyo 113-8656, Japan}
\affiliation{$^6$Wuhan National High Magnetic Field Center and School of Physics, Huazhong University of Science and Technology, 430074 Wuhan, China}

\date{\today}

\begin{abstract}
The recently discovered 1/9 magnetization plateau in the kagome antiferromagnet YCu$_3$(OH)$_{6.5}$Br$_{2.5}$ represents a new regime of frustrated quantum magnetism whose microscopic nature remains largely unexplored. Here we report thermal-transport measurements on this system within the lower portion of the 1/9 plateau (14--18\,T). Below the plateau onset, the longitudinal thermal conductivity $\kappa_{xx}$ decreases with magnetic field, consistent with enhanced spin-phonon scattering. In contrast, within the plateau, $\kappa_{xx}$ increases continuously from 14 to 18\,T at intermediate temperatures. This enhancement appears below $\sim$2 K, reaches a maximum near 1\,K, and is suppressed again at lower temperatures, with a sign reversal in $d\kappa_{xx}/dH$ below $\sim$0.7\,K. The anomaly defines a characteristic temperature near 1\,K, well below the energy scales associated with magnetization-changing excitations inferred from the plateau width, the Zeeman coupling at 18\,T, and the exchange interaction, when expressed in temperature units. This field evolution occurs while the magnetization remains nearly fixed at 1/9 of the saturation value. The contrast between an incompressible magnetization plateau and the temperature-field evolution of the thermal conductivity suggests that low-energy degrees of freedom within the plateau influence thermal transport. Their microscopic origin remains unresolved, and the present measurements cannot determine whether they carry heat directly or primarily modify phonon scattering.
No discernible thermal Hall signal is observed under the measured conditions, with the thermal Hall conductance per layer far below the thermal conductance quantum throughout the measured temperature range. This provides a quantitative constraint on chiral-state proposals predicting a response of this magnitude, without excluding all chiral states. These results establish anomalous thermal transport within the measured portion of the 1/9 plateau and motivate microscopic theories of its low-energy dynamics.
\end{abstract}

\maketitle
\newpage
 
Magnetization plateaus are hallmark signatures of frustration-induced quantum states in magnetic materials, in which the magnetization remains pinned at a quantized fraction of its saturation value over a finite field range, corresponding to an incompressible state with a finite gap to changes in magnetization \cite{takigawa2010magnetization,honecker2004magnetization}. In triangular-lattice Heisenberg antiferromagnets, for example, the 1/3 plateau arises from an up-up-down spin structure that belongs to a classically degenerate ground-state manifold but is selected and stabilized by quantum fluctuations via an order-by-disorder mechanism \cite{chubukov1991quantum}. In the Shastry-Sutherland magnet SrCu$_2$(BO$_3$)$_2$, by contrast, the 1/8, 1/4, and 1/3 plateaus have been identified with crystallized arrangements of localized triplet excitations \cite{miyahara2003theory}. While extensive efforts have been devoted to determining the magnetic structures of plateau states, considerably less is known about their low-energy excitations. In some cases, these excitations can be understood in terms of localized quasiparticles associated with the plateau structure, whereas in many frustrated magnets their nature remains unresolved. Elucidating these low-energy excitations is essential for identifying the underlying quantum degrees of freedom.

The kagome lattice antiferromagnet is a paradigmatic platform for quantum spin liquid (QSL) physics, yet the precise nature of its ground state has remained a subject of long-standing debate. Application of a magnetic field reveals a further layer of complexity: a rich sequence of magnetization plateaus, predicted theoretically at fractions including 1/9, 1/3, 5/9, and 7/9 of the saturation magnetization \cite{nishimoto2013controlling,capponi2013numerical}. The nature of the 1/9 plateau remains a matter of intense theoretical debate. Experimental access has been similarly limited: in the structurally disordered herbertsmithite family, long considered the prototypical realization of the spin-1/2 kagome antiferromagnet \cite{norman2016colloquium}, disorder has hindered the unambiguous observation of the theoretically predicted plateau sequence. Plateaus closer to saturation are comparatively well understood: the 7/9 plateau, for instance, is well established as a crystal of hexagon-localized magnons \cite{schulenburg2002macroscopic,capponi2013numerical}. As the magnetization is lowered, however, the character of the plateau states becomes increasingly debated. While such magnon-crystal descriptions remain widely discussed, other competing phases have also been proposed, including a kinetic-frustration-induced supersolid state on the low-field side of the 5/9 plateau \cite{plat2018kinetic} and a $\sqrt{3}\times\sqrt{3}$ valence-bond-crystal (VBC) state for the 1/3 plateau \cite{he2025nature}.

The recent discovery of YCu$_3$(OH)$_{6.5}$Br$_{2.5}$ (YCOB) has provided a new platform for exploring kagome quantum magnetism \cite{liu2022gapless,zeng2022possible,lu2022observation,chen2025kagome}. This spin-1/2 kagome antiferromagnet exhibits no magnetic order down to 50\,mK despite an exchange energy scale of $J\sim 80$ K and has attracted considerable attention as a candidate QSL in zero field, with several competing theoretical descriptions proposed for the ground state of the spin-1/2 kagome Heisenberg model \cite{sachdev1992kagome,jiang2008density,depenbrock2012nature,lauchli2016s,ran2007projected,iqbal2013gapless,he2017signatures}. Importantly, YCOB is essentially free from Cu/Y antisite disorder in the kagome plane. Magnetization measurements have recently revealed the first experimental realization of the long-predicted 1/9 plateau \cite{suetsugu2024emergent,jeon2024one,zheng2025unconventional}. The plateau extends from approximately 14 to 25\,T, and the magnetization curve remains nearly unchanged at least below 2\,K \cite{suetsugu2024emergent}, indicating a robust incompressible state. The microscopic nature of the 1/9 state remains under active debate, with recent reports proposing an interpretation based on quantum oscillations \cite{zheng2025unconventional}. The 1/9 state has attracted a variety of competing theoretical proposals, including hourglass VBC states \cite{picot2016spin,fang2023nature,morita2024valence}, windmill VBC states \cite{cheng2025variational}, a chiral $\mathbb{Z}_3$ topological quantum spin liquid \cite{he2024variational}, and a chiral spin-density-wave state \cite{djuric20252}. Despite this intense theoretical activity, its microscopic nature remains largely unexplored experimentally, primarily because of the high magnetic fields required to access the plateaus. Understanding its low-energy excitations is therefore essential for elucidating the nature of this newly discovered quantum state.

Thermal transport provides a particularly sensitive probe of low-energy excitations and has played a central role in the study of QSLs, for instance by revealing signatures of fractionalized quasiparticles in Kitaev materials \cite{kasahara2018majorana,yokoi2021half} and itinerant gapless excitations in triangular-lattice spin-liquid candidates \cite{yamashita2010highly}. Unlike magnetization or specific heat, which characterize the thermodynamics of a plateau state but are largely insensitive to whether its excitations are mobile or localized, thermal conductivity $\kappa_{xx}$ directly probes the propagation of heat-carrying excitations. Itinerant excitations can transport heat efficiently, whereas localized excitations can influence thermal conductivity indirectly through their interactions with mobile heat carriers. The thermal Hall conductivity $\kappa_{xy}$ offers a complementary, and more stringent, diagnostic: a finite $\kappa_{xy}$ can arise from excitations with nontrivial Berry curvature, providing a direct experimental test of proposals invoking chiral ground states \cite{zhang2024thermal,matsuda2025kitaev}. Thermal transport measurements within the 1/9 plateau therefore offer a route to constraining the mobility and possible topological character of its low-energy excitations, information that is largely inaccessible to thermodynamic or local spectroscopic probes alone.

 \begin{figure}[t]
\includegraphics[width=1\columnwidth]{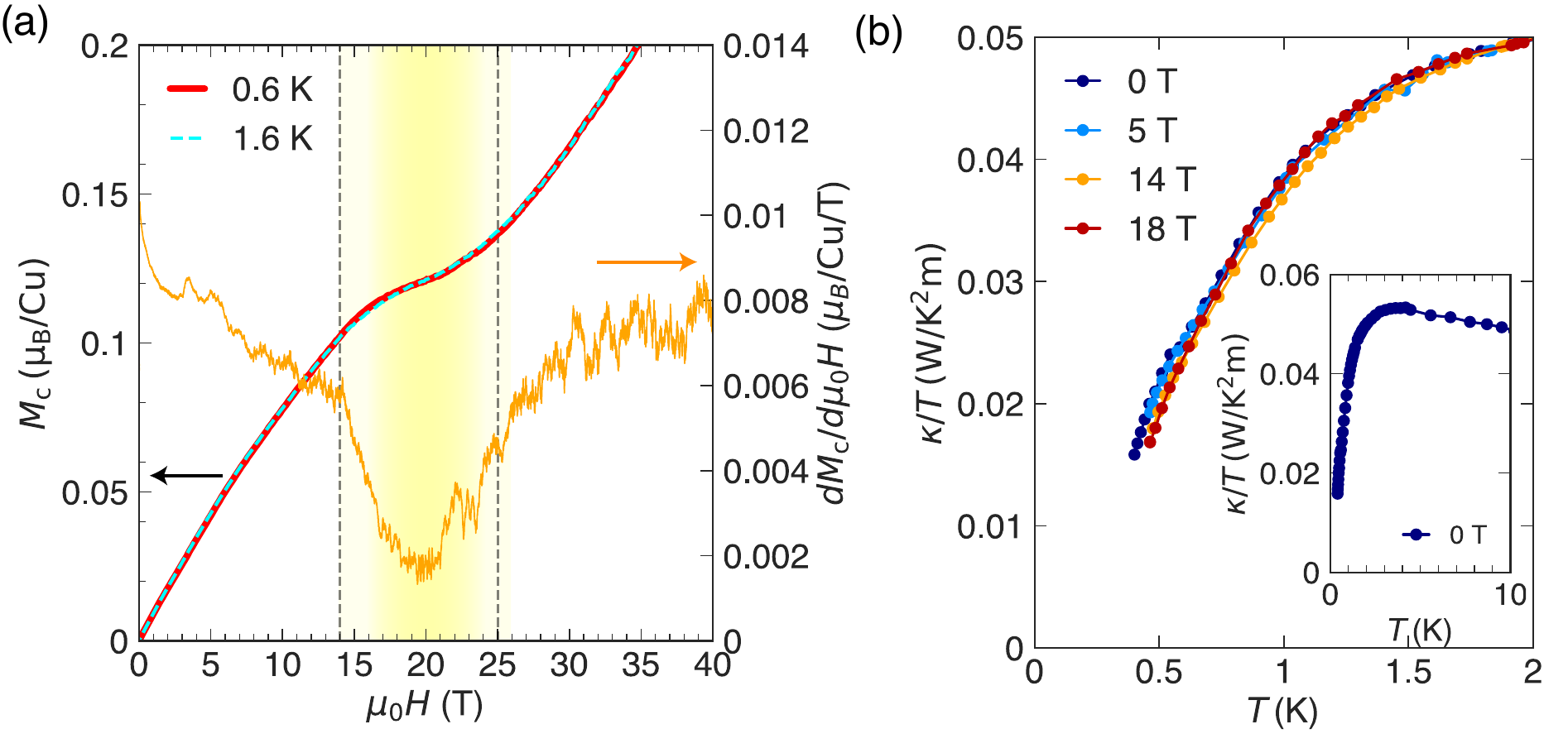}
\caption{(a) Magnetization $M_c$ for ${\bf H}\parallel c$ measured at 0.6 and 1.6\,K, together with its field derivative $dM_c/dH$ at 0.6\,K,  reproduced from Ref.~\cite{suetsugu2024emergent}.  The yellow-hatched region denotes the 1/9 magnetization plateau, and the dashed lines indicate its boundaries.
(b) Temperature dependence of $\kappa_{xx}/T$ measured at 0, 5, 14, and 18\,T. The inset shows the full temperature dependence of $\kappa_{xx}/T$ at zero field.   
} 
\label{fig:Mag}
\end{figure}

Here, we apply this approach to YCOB by measuring the in-plane longitudinal and Hall thermal conductivities for magnetic fields perpendicular to the kagome plane ({\boldmath $H$}$\parallel c$), within the lower portion of the 1/9 plateau, down to 0.4\,K and up to 18\,T. Previous thermal-conductivity measurements on YCOB by Hong \textit{et al}. extended up to 16 T~\cite{hong2022heat}; the present work extends these measurements further into the 1/9 plateau and adds an upper bound on the thermal Hall conductivity within the plateau. We uncover an anomalous field and temperature dependence of $\kappa_{xx}$ within the 1/9 plateau despite the nearly temperature-independent magnetization. Together with the absence of a detectable $\kappa_{xy}$ signal, these results place constraints on proposed descriptions of the 1/9 plateau and suggest the presence of low-energy dynamical degrees of freedom associated with its underlying quantum state.

Single crystals of YCOB were grown by a hydrothermal method. Previous magnetization measurements on crystals from the same growth batch as the crystal used for thermal transport in this study revealed clear plateaus at 1/9 and 1/3 of the saturation moment~\cite{suetsugu2024emergent,suetsugu2024gapless}. Thermal conductivity and thermal Hall conductivity were measured by a steady-state method in an 18 T superconducting magnet equipped with a $^3$He refrigerator at the National High Magnetic Field Laboratory (NHMFL), with the heat current applied within the kagome plane and the magnetic field applied along the $c$ axis. The thermal-transport measurements were performed on one crystal over two experimental runs at the NHMFL. Our zero-field $\kappa_{xx}/T$ and the field dependence of $\kappa_{xx}$ below the plateau onset are consistent with the results reported by Hong \textit{et al.} for independent crystals \cite{hong2022heat}, as discussed below, whereas the reproducibility of the anomaly within the plateau in other crystals has yet to be tested. The thermometers were calibrated at each measurement field. The Appendix describes the thermometer calibration, the preparation of the thermal contacts, and the estimated thermal conductance of the leads. All field-dependent $\kappa_{xx}(H)$ measurements were performed during decreasing-field sweeps to minimize possible extrinsic effects associated with magnet hysteresis. Fixed-field measurements of $\kappa_{xx}(T)$ on this crystal agreed to within approximately 1\% across different field histories. This value characterizes the relative reproducibility of the fixed-field measurements on this crystal. Cooling-rate-dependent low-temperature thermal conductivity has been reported in the organic spin-liquid candidate EtMe$_3$Sb[Pd(dmit)$_2$]$_2$ \cite{yamashita2020presence,yamashita2022resistivity}. In YCOB, we observed no discernible cooling-protocol dependence of $\kappa_{xx}$ under the conditions tested.

Figure~1(a) shows the field dependence of the magnetization $M_c$ and its field derivative $dM_c/dH$ of YCOB for ${\bf H}\parallel c$, reproduced from Ref.\,\cite{suetsugu2024emergent}. The 1/9 magnetization plateau extends from approximately 14\,T to 25\,T. The small but finite slope within the plateau regime has been attributed to Dzyaloshinskii-Moriya interactions. The $M_c(H)$ curves at 1.6 and 0.6\,K are nearly indistinguishable, demonstrating the thermal robustness of the plateau over this temperature range. $dM_c/dH$ exhibits a broad minimum around 19\,T, indicating that the highest field investigated in this study (18\,T) lies close to the center of the plateau.

The inset of Fig.\,1(b) shows the temperature dependence of $\kappa_{xx}/T$  measured in zero field on the same crystal. $\kappa_{xx}/T$ exhibits a broad maximum at $\sim$4\,K, characteristic of phonon-dominated heat transport. As shown in the main panel of Fig.\,1(b), a pronounced field dependence develops below approximately 2\,K. In the following, we focus on the low-temperature regime below 2 K, where the $M_c(H)$ curves are nearly temperature independent and show no discernible thermal broadening.

As shown in Fig.\,2, $\kappa_{xx}$ decreases nearly linearly with increasing magnetic field up to the plateau onset field $H_{\rm p}$=14\,T. In the same field range,  $M_c(H)$ increases approximately linearly with field. The suppression of $\kappa_{xx}$ is naturally attributed to enhanced spin–phonon scattering associated with field-induced spin polarization.  Upon entering the plateau regime above $H_{\rm p}$, however, the behavior of $\kappa_{xx}$ changes qualitatively. At 1.7\,K, $\kappa_{xx}$ exhibits only a weak increase with magnetic field. The field-induced enhancement above $H_{\rm p}$ becomes most pronounced near 1\,K, weakens again at lower temperatures, and eventually gives way to a field-induced suppression. At 0.58\,K, $\kappa_{xx}$ decreases monotonically with field throughout the entire field range investigated. This indicates that, within the plateau regime, the slope $\mathrm{d}\kappa_{xx}/\mathrm{d}H$ changes sign upon cooling, in contrast to the positive field dependence observed at higher temperatures.

At 0.8\,K and zero field, we find $\kappa_{xx} \approx 0.024 \mathrm{W K^{-1} m^{-1}}$, corresponding to $\kappa_{xx}/T \approx 0.03\,\mathrm{W\,K^{-2}\,m^{-1}}$, comparable to the values reported by Hong \textit{et al.} for samples 1 and 2~\cite{hong2022heat}. Both our data at 0.81\,K and their data at 0.82\,K show a minimum in $\kappa_{xx}$ near 14\,T. At 14\,T, $\kappa_{xx}$ is approximately $10\%$ below its zero-field value in our measurements and $12\%$ below its zero-field value in theirs. In their data, the field dependence between 14 and 16\,T changes from a slight increase at 0.82\,K to a nearly flat behavior at 0.61\,K and a continued decrease at 0.40\,K and below~\cite{hong2022heat}, consistent with the reversal of the field dependence that we observe below $\sim$0.7\,K. Hong \textit{et al.}~\cite{hong2022heat} also attributed the field-induced suppression of \(\kappa_{xx}\) below the plateau onset to phonon scattering by magnetic excitations. Extending our measurements to 18\,T allows us to clearly resolve the increase in $\kappa_{xx}$ above this minimum within the 1/9 plateau.

 \begin{figure}[t]
\includegraphics[width=0.55\columnwidth]{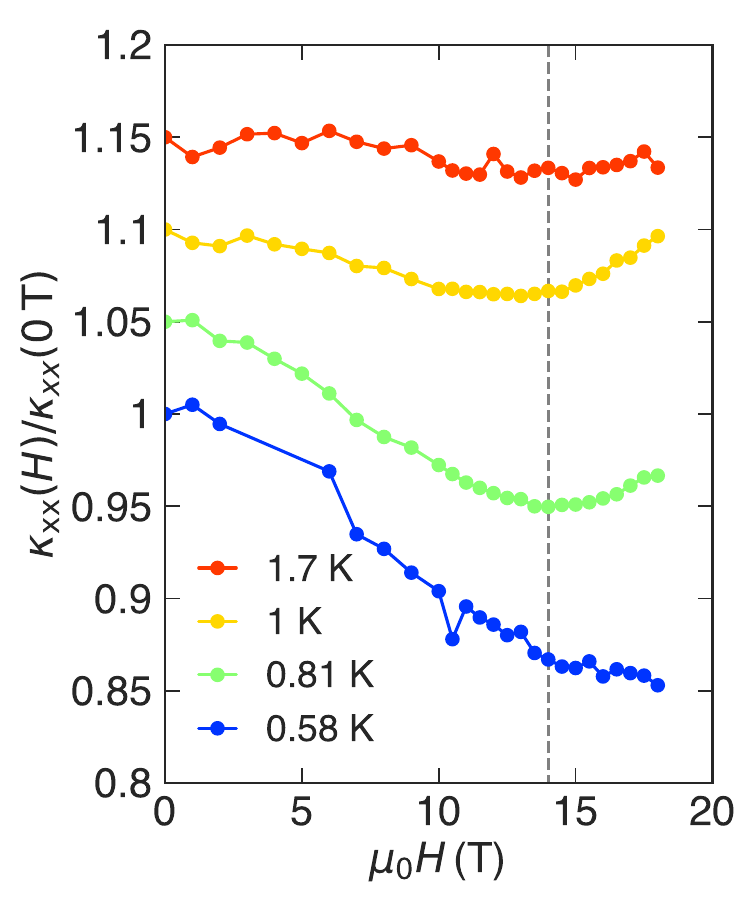}
\caption{ Magnetic-field dependence of the normalized thermal conductivity, $\kappa_{xx}(H)/\kappa_{xx}(0)$, at selected temperatures. Curves are vertically offset by 0.05 for clarity. The vertical dashed line marks the onset field of the 1/9 magnetization plateau, $H_{\rm p}$.
} 
\label{fig:kH}
\end{figure}

 \begin{figure}[t]
\includegraphics[width=\columnwidth]{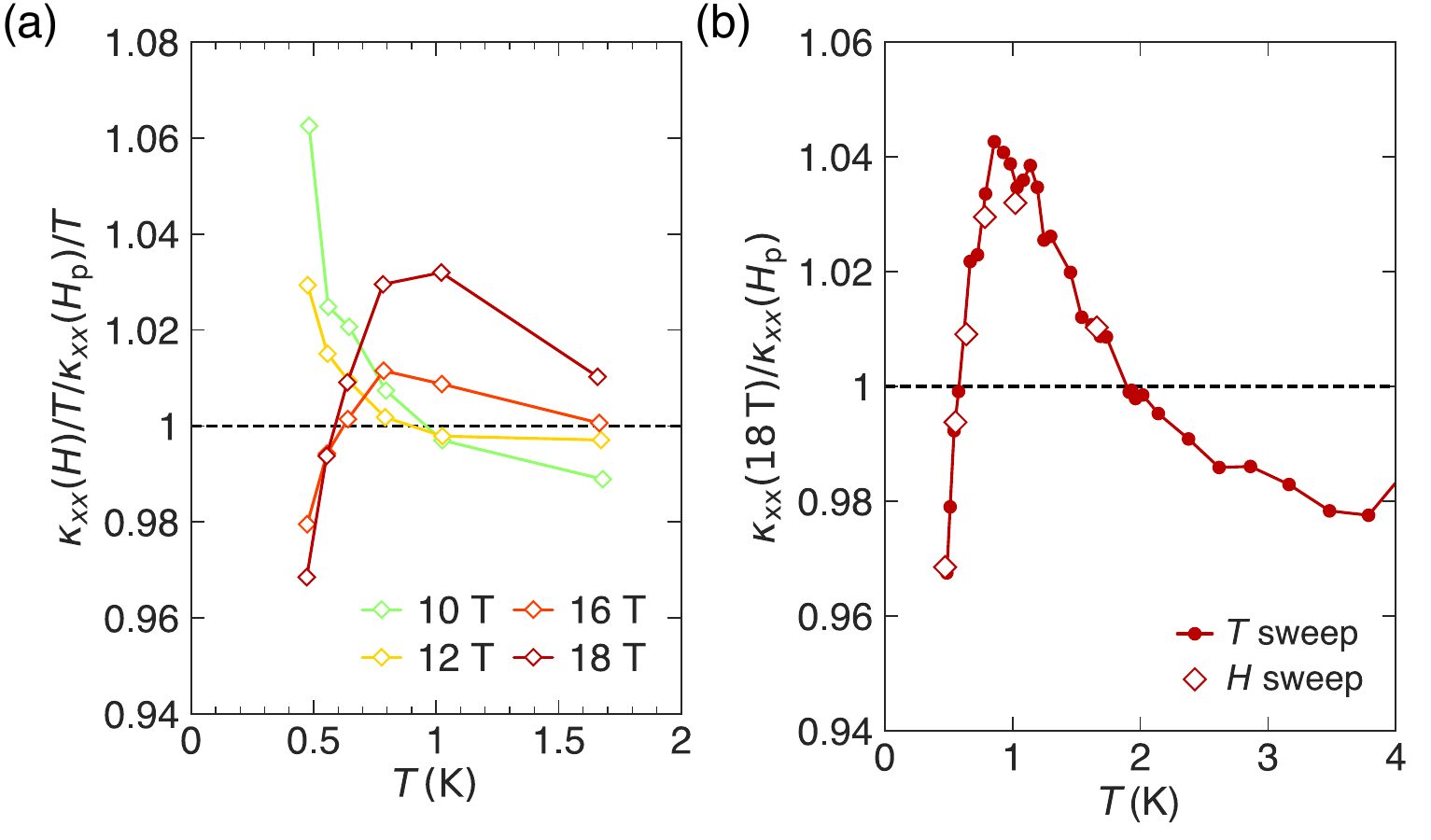}
\caption{ (a) Temperature dependence of the normalized thermal conductivity, $\kappa_{xx}(H)/\kappa_{xx}(H_{\rm p})$, at several magnetic fields. Here $H_{\rm p}$=14\,T corresponds to the onset field of the 1/9 magnetization plateau. (b) Temperature dependence of $\kappa_{xx}(18\,{\rm T})/\kappa_{xx}(14\,{\rm T})$ obtained from temperature sweeps (circles) and magnetic-field sweeps (diamonds). 
} 
\label{fig:kTnorm}
\end{figure}

We argue that the observed field- and temperature-dependent behavior in the plateau regime cannot be readily explained solely by gap-induced changes in spin-phonon scattering. Under the assumption that heat transport in this temperature range is dominated by phonons, the enhancement of $\kappa_{xx}$ would correspond to an increase in the phonon mean free path arising from reduced spin-phonon scattering due to the opening of the plateau gap to magnetization-changing excitations.
This gap vanishes at $H_p$ and grows with increasing field, reaching an estimated $\Delta/k_B \sim 10$~K near the plateau center. Within the measured range (14--18~T), the gap is therefore expected to increase from zero to several kelvin. In such a gap-opening scenario, the progressive freezing out of magnetization-changing excitations with increasing field could account for the increase of $\kappa_{xx}$ above $H_p$. However, this scenario also predicts that, at fixed field, spin--phonon scattering is increasingly suppressed upon cooling, because the thermal population of gapped excitations decreases exponentially. At $H_p$, where the gap vanishes, these excitations should remain thermally populated down to low temperatures, so the field-induced enhancement of $\kappa_{xx}$ relative to $H_p$ should persist or grow upon cooling. This is not observed. Instead, the enhancement is most pronounced around 1~K and weakens upon further cooling, and the field dependence within the plateau changes sign below $\sim 0.7$~K. This low-temperature reversal is inconsistent with a simple gap-induced reduction of spin--phonon scattering.
Possible contributions from additional low-energy excitations, either through direct heat transport or through modifications of phonon scattering, are discussed below.
Near 1 K, the specific heat peaks near the onset of the 1/9 plateau \cite{zheng2025thermodynamic} and then decreases with increasing field up to 18 T, while $\kappa_{xx}$ increases over this same field range.
Because the specific heat contains contributions from both localized and itinerant excitations, a direct comparison is not straightforward. Nevertheless, the contrasting field evolution of the two quantities suggests that the anomalous enhancement of $\kappa_{xx}$ cannot be attributed simply to an increase in the total density of low-energy states.

To gain further insight into the origin of this unusual behavior, we examine the temperature dependence of $\kappa_{xx}$. Figure\,3(a) shows $\kappa_{xx}(T,H)/\kappa_{xx}(T,H_{\rm p})$ at several magnetic fields. At 10 and 12\,T below the plateau onset, the temperature dependence is monotonic. In contrast, the characteristic broad maximum near 1\,K appears at both 16 and 18\,T within the plateau regime, suggesting that this nonmonotonic temperature dependence is associated with the plateau state. Figure\,3(b) displays the detailed temperature dependence at 18\,T, close to the center of the 1/9 plateau, normalized by the value at $H_{\rm p}$=14\,T. The ratio $\kappa_{xx}(18\,\mathrm{T})/\kappa_{xx}(14\,\mathrm{T})$ obtained from field sweeps agrees with that determined from temperature sweeps. The common geometric factor cancels in this ratio because the same crystal and contact configuration were used at both fields. 

Above approximately 2.5\,K, which lies in the temperature range where the 1/9 plateau becomes thermally broadened in magnetization measurements \cite{suetsugu2024emergent}, $\kappa_{xx}(T,H)/\kappa_{xx}(T,H_{\rm p})$ exhibits only a weak temperature dependence. This correspondence suggests that the anomalous temperature dependence develops as the 1/9 plateau becomes well established. Upon cooling below this temperature, however, it increases, reaches a broad maximum near 1\,K, and then decreases again at lower temperatures. Below approximately 0.6\,K, the ratio falls below unity, indicating that $\kappa_{xx}$ at 18\,T becomes smaller than at the plateau onset field. The slope $\mathrm{d}\kappa_{xx}/\mathrm{d}H$ within the plateau changes sign at a slightly higher temperature, $\sim$0.7 K (Fig.\,2). This intermediate-temperature enhancement followed by a low-temperature downturn, observed within the measured portion of the plateau regime, points to a characteristic temperature scale of order 1\,K associated with the thermal-transport anomaly. The nonmonotonic temperature evolution indicates that the relative field-induced enhancement of $\kappa_{xx}$ develops upon cooling toward this temperature scale but is suppressed again at lower temperatures. 

Although the detailed temperature dependence of this ratio can be influenced by the reference value at 14\,T, the reversal of the field dependence is also evident in Fig.\,2 and does not depend on this normalization. The maximum near 1\,K therefore characterizes the relative field-induced change, rather than an independently isolated heat-carrying contribution or a directly measured excitation gap. The microscopic origin of this characteristic temperature scale remains unclear and may provide important insight into the nature of the 1/9 plateau.

A related low-energy scale was reported by Hong et al.~\cite{hong2022heat}, who analyzed the field-induced suppression of $\kappa_{xx}$ in terms of phonon scattering by magnetic excitations with an activation gap of $\Delta/k_B \approx 1.4$\,K in zero field that decreases with increasing field up to $\sim$7\,T; above $\sim$10\,T, their data were better described by a power law. This energy scale is comparable to the characteristic temperature of $\sim 1$\,K identified here. However, a gap that continues to decrease with field would not by itself account for the enhancement of $\kappa_{xx}$ above $H_{\rm p}$ or for the reversal of its field dependence upon cooling. Whether the $\sim 1$\,K scale observed within the plateau is related to the excitations invoked by Hong \textit{et al.} cannot be determined from the present data.

The characteristic temperature scale associated with this anomaly is only of order 1\,K, substantially smaller than the temperature equivalents of the Zeeman energy ($\sim$20\,K), the gap to magnetization-changing excitations near the plateau center inferred from the plateau width ($\sim$10\,K), and the exchange interaction ($J\sim$80\,K). The emergence of such a distinct low-energy scale therefore suggests that the anomalous thermal transport cannot be understood as a simple consequence of thermal activation across the plateau gap. Instead, it points to additional low-energy degrees of freedom that influence heat transport within the measured portion of the plateau, either by carrying heat directly or by modifying phonon scattering.

A complementary constraint is provided by the field dependence within the plateau regime. Although the magnetization remains essentially fixed throughout the plateau, $\kappa_{xx}$ continues to vary substantially with magnetic field, even around 18\,T near the plateau center. Moreover, the sign of the change relative to $H_{\rm p}$ reverses between intermediate and low temperatures. This decoupling between heat transport and magnetization suggests the presence of additional low-energy degrees of freedom that influence thermal transport without a comparable change in the static magnetization. These may be itinerant excitations that carry heat directly or excitations that modify phonon scattering. The present measurements cannot distinguish between these possibilities.

 \begin{figure}[t]
\includegraphics[width=0.6\columnwidth]{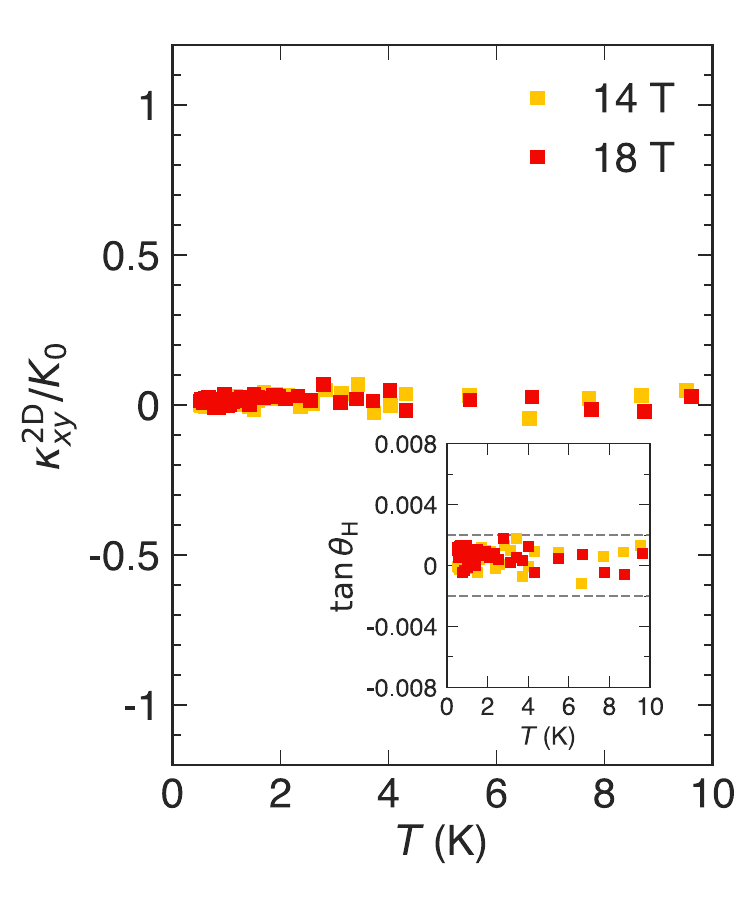}
\caption{ Temperature dependence of the thermal Hall conductance per layer, $\kappa_{xy}^{\rm 2D}$, normalized by the thermal conductance quantum $K_0=\pi^2k_{\rm B}^2T/(3h)$, at 14 and 18\,T. No discernible thermal Hall signal is observed within the experimental resolution. Below 4\,K, the experimental uncertainty in $\kappa_{xy}^{\rm 2D}/K_0$ is approximately $\pm0.03$. Inset: Thermal Hall angle, $\tan\theta_H\equiv\kappa_{xy}/\kappa_{xx}$, at the same fields. The dashed lines in the inset indicate $|\kappa_{xy}/\kappa_{xx}|=2\times10^{-3}$.
} 
\label{fig:Hall}
\end{figure}

A further clue to the nature of these excitations is provided by the thermal Hall effect. Figure\,4 displays the thermal Hall conductance per layer, $\kappa_{xy}^{\rm 2D}$, normalized by the thermal conductance quantum $K_0=\pi^2k_{\rm B}^2T/(3h)$, measured at the plateau onset field $H_{\rm p}$=14\,T and near the plateau center at 18\,T. We define $\kappa_{xy}^{\rm 2D}=d\kappa_{xy}$, where $d=0.60$\,nm is the spacing between adjacent kagome layers \cite{liu2022gapless}. The thermal Hall angle, $\tan\theta_H=\kappa_{xy}/\kappa_{xx}$, is shown in the inset. The transverse temperature difference was antisymmetrized with respect to magnetic-field reversal to remove field-even longitudinal contamination arising from thermometer misalignment. Within experimental resolution, no systematic thermal Hall signal is detected at either field. The thermal Hall conductance per layer remains far below $K_0$ throughout the measured temperature range. Below 4\,K, the experimental uncertainty in $\kappa_{xy}^{\rm 2D}/K_0$ is approximately $\pm0.03$. Over the entire temperature range investigated, the thermal Hall angle remains extremely small, with $|\kappa_{xy}/\kappa_{xx}| \lesssim 2\times10^{-3}$. The absence of a measurable thermal Hall response places constraints on theoretical proposals involving chiral plateau states. While a vanishing thermal Hall signal does not rigorously exclude all chiral states, including the recently proposed chiral $\mathbb{Z}_3$ topological QSL for which the Chern number is predicted to vanish \cite{he2024variational}, the present results provide a quantitative constraint on proposals predicting a thermal Hall response comparable to $K_0$ under the measured conditions.

The two leading VBC scenarios—the hourglass \cite{picot2016spin,fang2023nature,morita2024valence} and windmill \cite{cheng2025variational} states—describe plateau ground states built from localized valence-bond motifs. The localized character of these motifs does not, by itself, determine whether their excitations can propagate or influence phonon scattering. If the observed $\kappa_{xx}$ anomaly originates within a VBC description, it remains to be established whether its low-energy excitations can account for the observed field and temperature dependence through direct heat transport or modifications of phonon scattering. 

Our results do not uniquely determine the microscopic origin of these excitations. Nevertheless, they establish several key experimental constraints that any viable description of the 1/9 plateau must satisfy. In particular, the theory must account for a characteristic temperature scale of order 1\,K, the enhancement of $\kappa_{xx}$ with increasing field near this temperature and the reversal of its field dependence at lower temperatures within the measured portion of the plateau, and the absence of a detectable thermal Hall response under the measured conditions. These observations demonstrate that understanding the 1/9 plateau requires not only knowledge of its static magnetization structure but also an understanding of its low-energy excitation spectrum and the processes governing heat transport. They suggest that low-energy dynamical degrees of freedom influence heat transport while the uniform magnetization remains nearly constant.

The microscopic origin of these degrees of freedom remains an open question. One intriguing possibility is that they arise from collective modes associated with an enlarged unit cell, as proposed in VBC descriptions of the 1/9 plateau. In such a scenario, the characteristic temperature scale of order 1\,K could reflect internal dynamics of the plateau superstructure. Alternatively, they may originate from fractionalized quasiparticles of a more exotic quantum state. Their influence on thermal transport could arise either from direct heat conduction or from modifications of phonon scattering. Further theoretical and experimental work will be required to distinguish between these possibilities.

In summary, we have investigated thermal transport within the lower-field portion (14--18\,T) of the 1/9 magnetization plateau of the kagome antiferromagnet YCOB. We find an anomalous field and temperature dependence of the thermal conductivity within the plateau regime, with a field-induced enhancement near 1\,K and a reversal of the field dependence below approximately 0.7\,K. This characteristic temperature is well below the temperature equivalents of the energy scale for magnetization-changing excitations inferred from the plateau width, the Zeeman energy, and the exchange interaction. The evolution of $\kappa_{xx}$ despite the nearly field- and temperature-independent magnetization suggests that low-energy degrees of freedom influence heat transport within the plateau. 
The present measurements cannot determine whether these excitations carry heat directly or primarily modify phonon scattering. Their microscopic identity also remains unresolved.
At the same time, the absence of a detectable thermal Hall response provides a quantitative constraint on descriptions predicting a response comparable to the thermal conductance quantum under the measured conditions, without excluding all chiral plateau states. These results establish anomalous thermal transport within the measured portion of the 1/9 plateau and demonstrate that understanding this state requires knowledge of its low-energy excitation spectrum and heat-transport processes in addition to its static magnetization structure. They reveal an unexpected dynamical aspect of magnetization-plateau physics and provide new constraints on the microscopic nature of the 1/9 plateau state.

We thank G. Halasz and T. Shibauchi for insightful discussions. Thermal transport measurements in high fields were 
supported by the U.S. Department of Energy, Office of Science, National Quantum Information Science Research Centers, Quantum Science Center, while sample characterization was supported by the U.S. Department of Energy, Office of Basic Energy Sciences, Division of Materials Science and Engineering project ``Quantum Fluctuations in Narrow-Band Systems".  The work in Japan is supported by Grants-in-Aid for Scientific Research (KAKENHI) (No. JP25K00958) from the Japan Society for the Promotion of Science.
The work in Wuhan was supported by the National Natural
Science Foundation of China (No. 12274153) and the National Key R\&D Program of China (Grant No. 2024YFA1613100). S.H. acknowledges the Director's Postdoctoral Fellowship through the Laboratory Directed Research and Development Program at Los Alamos National Laboratory. A portion of this work was performed at the National High Magnetic Field Laboratory, which is supported by National Science Foundation Cooperative Agreement No. DMR-2128556 and the State of Florida and the U.S. Department of Energy.

 \section*{APPENDIX}
 \section*{Thermometer calibration and thermal contacts}

 We show the \(\kappa_{xx}\) data without error bars because the available measurements do not allow us to estimate the statistical uncertainty at each data point. Below, we describe the thermometer configuration and calibration, the preparation of the thermal contacts, and our estimate of heat leakage through the thermometer and heater leads.

We used bare-chip Cernox thermometers (CX-BR, Lake Shore Cryotronics). To calibrate each thermometer in a magnetic field, we measured its magnetoresistance at fixed temperatures. Below 1.5\,K, we held the temperature of the liquid $^{3}$He steady by applying constant heater power to the sorption pump. Above 1.5\,K, we used a capacitance thermometer as the temperature reference. At each field $H$, we fitted the temperature dependence of the field-induced resistance change $\Delta R(T,H)$ and added the fitted value to the zero-field resistance $R_0(T)$ to obtain $R(T,H)$. We then fitted $\ln T$ as a tenth-degree polynomial in $\ln R$ to obtain the calibration curve for each field. At individual calibration points, the absolute relative residual $|T-T_{\mathrm{fit}}|/T$ was typically below 0.3\%. The largest mean absolute relative residual for any calibration curve was approximately 0.18\%. In our measurements, $\Delta T/T$ was typically 2--4\%, roughly an order of magnitude larger than the typical relative fit residuals. Because the two thermometer readings are subtracted to obtain $\Delta T$, differences in their calibration errors can have a larger relative effect on $\Delta T$ than on either reading. We did not independently quantify this contribution to the uncertainty in $\Delta T$. However, the ratio $\kappa_{xx}(18~\mathrm{T})/\kappa_{xx}(14~\mathrm{T})$ obtained from temperature sweeps at fixed field agrees with that obtained from field sweeps at fixed temperature [Fig. 3(b)].

We attached silver wires (0.1\,mm in diameter) to the side of the sample with silver paste to form the thermal contacts. We did not independently determine the thermal resistance of the contacts. To minimize heat leakage through the leads, we used four manganin wires for each of the three thermometers and for the heater. Each set consisted of two insulated wires of diameter $25\,\mu\mathrm{m}$ and two bare wires of diameter $10\,\mu\mathrm{m}$. The typical room-temperature resistance per wire was $30\,\Omega$ for the insulated wires and $80\,\Omega$ for the bare wires, corresponding to estimated lengths of 3.1\,cm and 1.3\,cm, respectively. Using these lengths and the reported thermal conductivity of manganin at 1\,K~\cite{Peroni1999thermal}, we estimated the combined thermal conductance of all 16 leads to be 14\,nW/K. This is approximately 0.2\% of the sample thermal conductance at 1\,K ($7.2\,\mu\mathrm{W/K}$), suggesting that heat leakage through the leads is small near the temperature of the anomaly.

\bibliographystyle{apsrev4-2}
\bibliography{Ref_YCOB_kappa}

\clearpage

\end{document}